\documentclass{nwkltrs}

\usepackage{booktabs,url}

\sidecaptionvpos{figure}{c}

\begin{document}

\title{Interevent time distributions of team communication in online games}
\headertitle{Interevent time distributions in online games}

\author[1]{Jin Han}
\author[1,2]{Petter Holme}

\affil[1]{Department of Computer Science, Aalto University, Espoo, Finland}
\affil[2]{Center for Computational Social Science, Kobe University, Kobe, Japan}

\twocolumn[%
\begin{@twocolumnfalse}
  \vspace{-15mm}
\maketitle
\begin{abstract}
\noindent Team chat in multiplayer online games is many-to-many communication embedded in a shared task of limited duration. We analyze timestamped team chat from 10{,}000 Dota~2 matches in five game modes and test three hypotheses about how the timing of messages is generated: a single renewal process, a two-regime process of conversational bursts and silences, and a separate process for the first message of a match. A single process is rejected. The exponential distribution fails by a wide margin in every mode, and even the best single distribution, the lognormal, is outperformed by a two-regime model. Gaps within bursts follow a narrow lognormal distribution with a typical value of 3.5--4.7\,s, and silences between bursts follow a broader lognormal distribution with a typical value of 2.5--3.5\,min. Together, the two regimes reproduce the full inter-event-time distribution, which is heavy-tailed but not a power law. The time to the first message is light-tailed and close to Weibull in untruncated fits, with a median of 5.5--10.4\,min; its hazard decreases in five modes and $\hat{k}$ is sensitive to match duration truncation. Team chat is therefore best described by three phases, namely initiation, exchange within bursts and silence between bursts. All game modes share this structure but differ in parameter values, and the results are robust to the threshold used to detect bursts. Heavy-tailed time statistics in group communication can thus arise from a mixture of regimes that are not memoryless rather than from a single generative mechanism.
\end{abstract}
\vspace{5mm}
\end{@twocolumnfalse}]
\thispagestyle{empty}

\section{Introduction}

Team communication is a central component of coordination in multiplayer online games. Players exchange information under time pressure, changing task demands and a finite match duration, often in temporary teams of strangers who must learn to coordinate within minutes~\cite{kou2014playing}. Although in-game chat is often studied through its content, the timing of communication is also informative: when players start communicating, how rapidly they respond during active exchanges, and how long teams remain silent between conversational episodes all reflect coordination and engagement.

The temporal organization of human activity is known to deviate from homogeneous Poisson processes. Studies of e-mail, phone calls, web browsing and online communication have shown that human actions often occur in bursts separated by long inactive periods~\cite{karsai_book,barabasi2005origin,vazquez2007impact,eckmann2004entropy,goh2008burstiness,jo2012circadian}. Such non-Poissonian timing affects dynamical processes on temporal networks, including information diffusion and spreading~\cite{vazquez2007impact,karsai2011small,miritello2011dynamical}. The search for universal laws was originally a strong driving force for this field of human dynamics~\cite{barabasi2005origin,JOHANSEN2004286,JUSUP20221}, but over the last decade or so the emphasis has shifted towards identifying specific mechanisms in specific systems~\cite{holme2019rare,karimi}.

Heavy-tailed empirical distributions require careful interpretation. Apparent power laws can arise from circadian rhythms, aggregation, switching between a few activity states or finite observation windows, rather than from scale-free dynamics~\cite{malmgren2008poissonian,clauset2009powerlaw,newman2005power,okada2020long,kivela2015estimating}. Likelihood-based model comparison is therefore needed to distinguish exponential, Weibull, lognormal and power-law alternatives~\cite{clauset2009powerlaw,akaike1974new,schwarz1978estimating}. Finite observation windows are especially relevant for first-event times: analyses of bounded movement records have shown that conclusions about heavy-tailed behavior can change when initial events and boundary effects are modeled explicitly~\cite{edwards2007revisiting}. Competitive online matches provide a similar setting, since all communication occurs within a fixed task episode.

Most empirical work on bursty communication concerns dyadic interaction or aggregated individual activity, although many social interactions take place in groups, which are increasingly studied as higher-order networks~\cite{battiston2020networks}. Face-to-face group interactions are bursty~\cite{cencetti2021temporal}, groups form and dissolve with characteristic dynamics~\cite{iacopini2024temporal}, and activity in multi-user chat channels is heavy-tailed, as in other forms of communication~\cite{garas2012emotional}. Group conversation also differs from dyadic exchange: its organization changes with group size~\cite{fay2000group}, the fastest of several potential responders sets the gap between turns~\cite{holler2021competition}, and in multi-party text chat, exchanges interleave~\cite{herring1999interactional}.

Team chat in multiplayer games adds a shared task. Communication competes with gameplay, which offers alternatives to text such as non-verbal pings~\cite{leavitt2016ping} and the shared view of the game~\cite{gergle2004language}. Teams alternate between action and transition phases~\cite{marks2001temporally} and shift from explicit to implicit coordination under stress~\cite{entin1999adaptive}, and effective teams differ from ineffective ones in the structure of their early interaction~\cite{zijlstra2012setting}. The equality of conversational turn-taking is associated with the collective intelligence of a group~\cite{woolley2010evidence}, which in turn predicts team performance in an online battle-arena game~\cite{kim2017makes}. Online games therefore offer a controlled setting for studying burstiness in bounded, goal-oriented group communication.

In this paper, we analyze timestamped team-chat logs from Dota~2 matches across five game modes: Captains Mode, Ranked All Pick, Random Draft, Single Draft and All Pick. We distinguish the time to the first message, which marks the start of communication, from the subsequent inter-event times, which occur after a conversation has begun, and test three hypotheses. Under H1, all intervals, including the time to the first message, are drawn from a single renewal process~\cite{cox1962renewal,daley2003introduction}, of which the homogeneous Poisson process is a special case. Under H2, the gaps after the first message come from two regimes, rapid exchanges within conversational bursts and longer silences between them~\cite{wu2010evidence,abney2018bursts}. Under H3, the first message is produced by a separate initiation process. H2 and H3 can hold together, in which case chat follows three phases: initiation, exchange within bursts and silence between bursts.

We fit exponential, Weibull, lognormal and power-law models by maximum likelihood and compare them with the Akaike and Bayesian information criteria (AIC and BIC), likelihood-ratio tests and complementary cumulative distribution functions~\cite{akaike1974new,schwarz1978estimating,clauset2009powerlaw,newman2005power}. Bursts are identified with a silence threshold, following standard approaches in bursty human dynamics~\cite{karsai_book,karsai2011small,malmgren2008poissonian}. We then test whether the two regimes reconstruct the full distribution and whether the results depend on the threshold.

The rest of the paper is organized as follows. Section~\ref{sec:prelim} describes the data and the analytical framework, Section~\ref{sec:results} presents the results for each hypothesis and game mode, and Section~\ref{sec:conclusion} discusses them in the context of group communication and team coordination.

\section{Preliminaries}\label{sec:prelim}

\subsection{Dataset}

Our Dota~2 dataset contains matches drawn from five game modes:, \emph{Captains Mode}, \emph{Ranked All Pick} \emph{Random Draft}, \emph{Single Draft}, and \emph{All Pick}. For each mode, we collected 2{,}000 matches. Each match consists of a sequence of chat messages with timestamps measured in seconds from the start of the game. For a given match~$m$, the chat log is represented as
\begin{equation}
 \text{chat}_m = \{ t_1, t_2, \ldots, t_k \},
\end{equation}
where $t_i$ denotes the time of the $i$-th chat message. Matches containing fewer than two messages were excluded from inter-event–time analysis, since at least one temporal gap is required.

\begin{figure}[htbp!]
 \centering
 \includegraphics[width=\columnwidth]{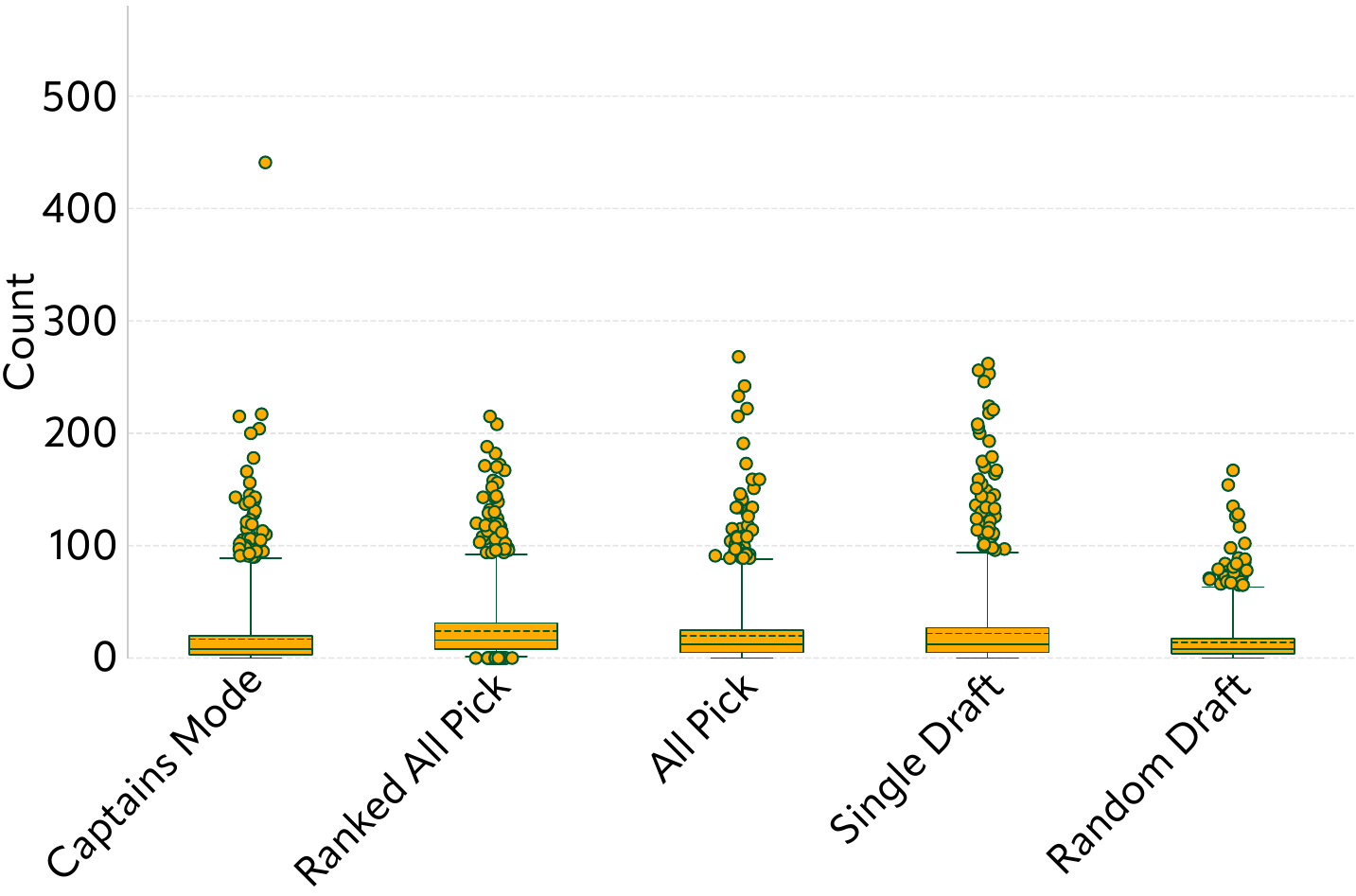}
 \caption{Distribution of the number of chat messages per match across the five Dota~2 game modes (95\% range). Each box shows the interquartile range, with the median indicated by a horizontal line and the mean with a dashed line. Whiskers extend to the 95th percentile, and points beyond represent extreme high- or low-chat matches. Ranked All Pick exhibits the highest typical chat volume, while Captains Mode and Random Draft show substantially lower message counts.}
 \label{fig:boxplot}
\end{figure}

Table~\ref{tab:chat_means} reports the mean number of chat messages per match for each game mode. While the bulk of matches contain relatively few chat messages, all modes exhibit substantial variability and heavy-tailed behavior. Figure~\ref{fig:boxplot} shows 95\%-range box-and-whisker plot of the number of chat messages per match across modes.

\begin{table}[h!]
\centering
\begin{tabular}{lcc}
\hline
\textbf{Game mode} & \textbf{Chat count} & \textbf{Percentage chat-less} \\
\hline
Captains Mode & 14.6 & 58.3\\
Ranked All Pick & 26.6 & 30.6\\
Random Draft & 22.9 & 24.7\\
Single Draft & 23.6 & 23.5\\
All Pick & 17.2 & 20.7\\
\hline
\end{tabular}
\caption{Mean number of chat messages per match and the percentage of matches without any chat across game modes.}
\label{tab:chat_means}
\end{table}

\subsection{Overview of analytical approach}

Our goal is to characterise the temporal structure of player communication and to determine whether chat activity can be explained by a single stochastic process or whether it exhibits distinct behavioral regimes. To this end, we analyze the inter-event time distribution of chat messages across five Dota~2 game modes and compare several competing generative models. Our methodology combines (i) maximum-likelihood estimation of classical candidates such as the power law, exponential, lognormal, and Weibull distributions~\cite{clauset2009powerlaw}; (ii) likelihood-based model selection using AIC and BIC~\cite{akaike1974new, schwarz1978estimating}; (iii) tail diagnostics for detecting heavy-tailed behavior~\cite{newman2005power}; and (iv) a burst-identification procedure that separates rapid conversational bursts from longer silent periods, following standard approaches in bursty human dynamics~\cite{karsai2011small, malmgren2008poissonian}. This framework allows us to test whether chat timing is consistent with a homogeneous Poisson process, whether communication is better described by a mixture of within-burst and between-burst dynamics, and whether the first chat message in each match can be attributed to a distinct generative mechanism.

\subsection{Hypotheses}
\label{subsec:Hypotheses}

To answer our research question---how players produce chat messages over time, and whether chat behavior exhibits evidence of burstiness or multiple temporal regimes---we evaluate three competing hypotheses describing the generative process underlying inter-event times. Let $\tau$ denote the inter-event time between adjacent chat messages, and let ``first-chat time'' refer to the delay before the first message in a match.

\paragraph{H1: Single-regime model.}
Under this hypothesis, all inter-event times across the entire match are generated by a \emph{single} stationary renewal process~\cite{cox1962renewal}. 
We test whether the full distribution of $\tau$ is well described by a one-parameter exponential distribution (homogeneous Poisson process), or by standard heavy-tailed alternatives such as the lognormal or Weibull. If H1 holds, the same distribution governs both the first message and all subsequent messages, implying a time-homogeneous communication mechanism.

\paragraph{H2: Two-regime model (burst + idle structure).}
Here, we posit that chat activity consists of two distinct temporal regimes: (1) \emph{within-burst} gaps, corresponding to rapid exchanges within a local conversation burst, and (2) \emph{between-burst} gaps, corresponding to long silent intervals between conversational episodes. Under H2, the observed $\tau$ distribution is a mixture of these two regimes:
\begin{equation}
\tau \sim p f_{\text{within}} + (1-p) f_{\text{between}},
\end{equation}
where $f_{\text{within}}$ and $f_{\text{between}}$ are modeled as parametric distributions. Mixture representations of this form are commonly used to capture heterogeneous temporal processes and regime switching in human activity patterns~\cite{malmgren2008poissonian, karsai2011small}. This hypothesis predicts heavy-tailed behavior and short-term temporal correlation within bursts. We test whether these two components are statistically identifiable and whether each is better supported than a single exponential model.

\paragraph{H3: Distinct generative process for the first chat message.}
This hypothesis proposes that the time until the first chat message arises from a different generative mechanism than the subsequent inter-event times. In contrast to within-burst and between-burst gaps, the first-chat time may reflect an initiation delay before conversational activity begins. Formally, we test whether the distribution of first-chat times differs significantly from the distribution governing $\tau$ after chat activity has started, consistent with models that separate initiation dynamics from ongoing event generation~\cite{daley2003introduction}. If supported, H3 implies a ``startup phase'' separate from the burst/idle structure that governs ongoing chat.

\subsection{Analytical framework}
\label{sec:framework}

\paragraph{Observables.}
For match $m$, let $t_{m,1}\le t_{m,2}\le\dots\le t_{m,k_m}$ denote the ordered chat timestamps, measured in seconds from the start of the match, and let $T_m$ denote the duration of the match. 
We analyze two quantities,
\begin{equation}
 T_{1,m} = t_{m,1},
 \qquad
 \tau_{m,i} = t_{m,i+1}-t_{m,i},\quad i=1,\dots,k_m-1,
 \label{eq:observables}
\end{equation}
namely the time to first chat and the inter-event times. Within each game mode we pool these quantities across matches into the samples $\mathcal{T}_1=\{T_{1,m}: k_m\ge 1\}$, of size $n_1$, and $\mathcal{T}=\{\tau_{m,i}: k_m\ge 2\}$, of size $n$. Matches without any
message therefore contribute no observations, and the analysis of first-chat times is conditional on at least one message being sent. The interval between the last message and the end of the match, $T_m-t_{m,k_m}$, is right-censored and is not used.

\paragraph{Temporal resolution.}
Timestamps are recorded with one-second resolution, so inter-event times take integer values, and two messages logged within the same second give $\tau=0$. We treat $T_1$ and $\tau$ as continuous random variables. Since the lognormal, Weibull, and power-law densities below are defined only for strictly positive arguments, we exclude zero-valued gaps in the analysis below (unless explicitly mentioned).

\paragraph{Generative model.}
We model the chat sequence of each match as a modified (delayed) renewal process~\cite{cox1962renewal,daley2003introduction}: intervals are mutually independent, the first interval has density $f_1$, and all subsequent intervals share a density $f_\tau$. The likelihood of match $m$ is then
\begin{equation}
 L_m = f_1(T_{1,m}) \prod_{i=1}^{k_m-1} f_\tau(\tau_{m,i}), \label{eq:renewal-likelihood}
\end{equation}
and the log-likelihood of a game mode, $\ell=\sum_m \ln L_m$, separates into a term that depends only on $\mathcal{T}_1$ and a term that depends only on $\mathcal{T}$. The two parts of the model can therefore be estimated independently. The hypotheses above correspond to constraints on $(f_1,f_\tau)$:
\begin{itemize}
 \item H1: $f_1=f_\tau=f(\cdot\mid\boldsymbol\phi)$ for a single parametric family $f$, i.e.\ an ordinary renewal process;
 \item H2: $f_\tau$ is a two-regime density composed of a within-burst and a between-burst component (Section~\ref{sec:H2});
 \item H3: $f_1\neq f_\tau$, i.e.\ the first message follows its own distribution (Section~\ref{sec:H3}).
\end{itemize}
H2 and H3 are not mutually exclusive; together they define the three-phase model described at the end of Section~\ref{sec:H3}.

Equation~\eqref{eq:renewal-likelihood} treats successive gaps as independent and describes their marginal distribution, as is standard in the analysis of bursty inter-event times~\cite{karsai_book}. Gaps within a match are not independent in practice. We therefore use likelihoods for point estimation and model ranking, and quantify uncertainty with a bootstrap that resamples whole matches (see below) and thereby preserves within-match dependence.

\paragraph{Candidate distributions.}

We consider the following families, each with $K$ free parameters:
\begin{subequations}
\begin{align}
 \text{Exponential: } & f(x) = & \lambda e^{-\lambda x}, \label{eq:exp}\\
 \text{Lognormal: } & f(x) =&  \frac{1}{x\sigma\sqrt{2\pi}} \exp\!\left[-\frac{(\ln x-\mu)^2}{2\sigma^2}\right],  \label{eq:lognorm}\\
 \text{Weibull: } & f(x) =& \frac{k}{\lambda}\left(\frac{x}{\lambda}\right)^{k-1} \exp\!\left[-\left(\frac{x}{\lambda}\right)^{k}\right],   \label{eq:weibull}\\
 \text{Power law: } & f(x) = & \frac{\alpha-1}{x_{\min}} \left(\frac{x}{x_{\min}}\right)^{-\alpha},   \label{eq:powerlaw}
\end{align}
\end{subequations}
where $x$ is positive except the power-law where $x\ge x_{\min}$ for a model parameter $x_{\min}$.
Here $\lambda$ is a rate for the exponential and a scale for the Weibull. A Weibull with $k=1$ is an exponential with rate $1/\lambda$, so the exponential is nested within the Weibull. We will only briefly, for historical reasons~\cite{holme2019rare}, compare the data with a power law since it is never even a distant match to the data.

We write $F$ and $S=1-F$ for the cumulative distribution and survival functions. When a variable is restricted to an interval $(a,b]$, we use the truncated density
\begin{equation}
 f^{(a,b]}(x)=\frac{f(x)}{F(b)-F(a)},\qquad a<x\le b, \label{eq:truncated}
\end{equation}
which integrates to one on $(a,b]$. Truncated densities are used for the burst regimes and for first-chat times.

\paragraph{Estimation and model selection.}
Parameters are estimated by maximum likelihood, in closed form for the untruncated exponential and lognormal and for the power law with fixed $x_{\min}$, and numerically otherwise. Models fitted to the same sample are compared with the AIC and BIC~\cite{akaike1974new,schwarz1978estimating},
\begin{equation}
 \mathrm{AIC}=2K-2\hat\ell,\qquad \mathrm{BIC}=K\ln n-2\hat\ell,
 \label{eq:aic-bic}
\end{equation}
where $\hat\ell$ is the maximised log-likelihood and $n$ the sample size; lower values indicate stronger support. Information criteria are comparable only between models fitted to identical observations, so all candidates for a given sample are fitted to the same set of values. For nested models we also use the likelihood-ratio statistic $\Lambda=2(\hat\ell_{\text{full}}-\hat\ell_{\text{restricted}})$, which under the restricted model is asymptotically $\chi^2$-distributed with degrees of freedom equal to the number of restrictions. In particular, the test of exponential against Weibull ($k=1$) has one degree of freedom. With samples of $10^3$--$10^5$ observations, small departures from a model produce large differences in information criteria and very small $p$-values, and the independence assumption makes nominal $p$-values anti-conservative. We therefore interpret these statistics together with the graphical diagnostics below rather than in isolation.

\paragraph{Diagnostics and uncertainty.}
For each sample we compare the empirical complementary cumulative distribution function (CCDF), $\hat S(x)=n^{-1}\,\#\{j: x_j>x\}$, with the fitted survival function $S(x\mid\hat{\boldsymbol\phi})$ on logarithmic axes, which makes deviations in the tail visible~\cite{newman2005power}. In our analysis of the tail-behavior, Following Ref.~\cite{clauset2009powerlaw}, we use the Kolmogorov--Smirnov distance $D=\sup_x|\hat F(x)-F(x\mid\hat{\boldsymbol\phi})|$ as a goodness-of-fit measure.

Uncertainty is quantified by a nonparametric bootstrap at the level of matches. Within each game mode, we resample matches with replacement, recompute $\mathcal{T}_1$ and $\mathcal{T}$ (including the burst classification of Section~\ref{sec:H2}), and refit all models, using 100 replicates. Percentile intervals over the replicates give confidence intervals for parameters and pointwise 95\% bands for the empirical CCDFs. A difference in a parameter between two game modes is considered significant when the 95\% bootstrap interval of the difference, computed from independent resamples of the two modes, excludes zero.

\subsection{Testing H1: single-regime renewal process}
\label{sec:H1}

Under H1, the first-chat time and all inter-event times are independent draws from one distribution,
\begin{equation}
 T_1,\ \tau_1,\ \tau_2,\ \dots\ \overset{\text{i.i.d.}}{\sim}\
 F(\cdot\mid\boldsymbol\phi),
 \label{eq:H1}
\end{equation}
so that communication is a time-homogeneous process with no distinction between starting a conversation and continuing one. Equation~\eqref{eq:H1} treats the start of the match as a renewal point. This is natural because all players begin the match at the same moment; for a stationary process observed from an arbitrary time origin, $T_1$ would instead follow the forward-recurrence density $S_\tau(x)/\mathrm{E}[\tau]$~\cite{cox1962renewal}. H1 contains the homogeneous Poisson process as the special case in which $F$ is exponential. It has two testable implications.

First, the inter-event times $\mathcal{T}$ should be described by a single family. For each game mode, we fit the exponential, lognormal, Weibull, and power-law distributions, Eqs.~\eqref{eq:exp}--\eqref{eq:powerlaw}, to the pooled inter-event times and compare them using AIC and BIC, the likelihood-ratio test of exponential against Weibull, and CCDF diagnostics. For the power law, we fix $x_{\min}=1$\,s, the timestamp resolution, so that it is fitted to the same observations as the other candidates; its exponent then has the closed-form estimate~\cite{clauset2009powerlaw}.
\begin{equation}
    \hat\alpha=1+n\left[\sum_{j}\ln(x_j/x_{\min})\right]^{-1}
\end{equation} Rejecting the exponential rules out a homogeneous Poisson process but not H1 itself, since a single heavy-tailed renewal distribution remains possible. The decisive comparison for this implication is with the two-regime model, which nests every single-family model
(Section~\ref{sec:H2}).

Second, $T_1$ should follow the same distribution as $\tau$. This is tested in Section~\ref{sec:H3}, Eq.~\eqref{eq:homogeneity}. H1 is rejected if the two-regime model is preferred over all single-family models for $\mathcal{T}$, or if $T_1$ and $\tau$ differ in distribution.

\subsection{Testing H2: two-regime burst structure}
\label{sec:H2}

\paragraph{Burst identification.}
Following standard practice for bursty event sequences~\cite{karsai2011small,karsai_book}, we define bursts by a silence threshold $\theta$: a burst is a maximal run of messages in which successive messages are separated by at most $\theta$. Each inter-event time is accordingly labeled
\begin{equation}
 \tau_{m,i}\le\theta \;\Rightarrow\; \text{within-burst}, ~ \tau_{m,i}>\theta \;\Rightarrow\; \text{between-burst},
 \label{eq:classification}
\end{equation}
which partitions $\mathcal{T}$ into $\mathcal{T}_w$ and $\mathcal{T}_b$, of sizes $n_w$ and $n_b=n-n_w$. We report results for $\theta=30$\,s and repeat the full analysis for $\theta\in\{10,20,30,45,60\}$\,s.

\paragraph{Two-regime model.}
Under H2, gaps below and above the threshold are generated by different distributions. We write the corresponding density as
\begin{equation}
 f_\tau(x)=
 \begin{cases}
 p_w\,\dfrac{f_w(x\mid\boldsymbol\phi_w)}{F_w(\theta\mid\boldsymbol\phi_w)},
 & 0<x\le\theta,\\[2.5ex]
 (1-p_w)\,\dfrac{f_b(x\mid\boldsymbol\phi_b)}{S_b(\theta\mid\boldsymbol\phi_b)},
 & x>\theta,
 \end{cases}
 \label{eq:two-regime}
\end{equation}
where $p_w$ is the probability that a gap is within-burst, and the components $f_w$ and $f_b$ are taken from the exponential, lognormal, and Weibull families. Each component is truncated at $\theta$ (Eq.~\eqref{eq:truncated}), so that Eq.~\eqref{eq:two-regime} integrates to one. The log-likelihood separates into three terms,
\begin{eqnarray}
 \ell & = &n_w\ln p_w + n_b\ln(1-p_w) + \sum_{\tau\in\mathcal{T}_w}
 \ln\frac{f_w(\tau\mid\boldsymbol\phi_w)}{F_w(\theta\mid\boldsymbol\phi_w)} \nonumber\\ & + & \sum_{\tau\in\mathcal{T}_b} \ln\frac{f_b(\tau\mid\boldsymbol\phi_b)}{S_b(\theta\mid\boldsymbol\phi_b)},
 \label{eq:two-regime-loglik}
\end{eqnarray}
so the maximum-likelihood estimate of the mixing weight is the empirical proportion $\hat p_w=n_w/n$, and $\boldsymbol\phi_w$ and $\boldsymbol\phi_b$ are obtained by fitting truncated distributions to $\mathcal{T}_w$ and $\mathcal{T}_b$ separately. Within each regime, we select the family using AIC and BIC, the likelihood-ratio test of exponential against Weibull, and CCDF diagnostics.

\paragraph{Testing for distinct regimes.}
Truncation is what makes the two fits informative. If all inter-event times came from a single distribution $f(\cdot\mid\boldsymbol\phi)$, truncated fits to $\mathcal{T}_w$ and $\mathcal{T}_b$ would both estimate the same $\boldsymbol\phi$, whereas untruncated fits would differ simply because one sample is bounded above by $\theta$ and the other below. Setting $\boldsymbol\phi_w=\boldsymbol\phi_b=\boldsymbol\phi$ and $p_w=F(\theta\mid\boldsymbol\phi)$ in Eq.~\eqref{eq:two-regime} recovers $f(\cdot\mid\boldsymbol\phi)$ exactly, so each single-family model of Section~\ref{sec:H1} is nested in the two-regime model built from the same family, with $K+1$ restrictions. We assess H2 in three ways: (i) by comparing the bootstrap intervals of $\hat{\boldsymbol\phi}_w$ and $\hat{\boldsymbol\phi}_b$ within a common family; (ii) by comparing the two-regime model with the single-family models of Section~\ref{sec:H1} on the full sample $\mathcal{T}$, using AIC and BIC with $K_w+K_b+1$ parameters for the two-regime model and, when both components belong to the same family as the single-regime model, the likelihood-ratio statistic with $K+1$ degrees of freedom; and (iii) by the reconstruction test below. H2 is supported if the regime parameters differ and the two-regime model is preferred over every single-family model. The threshold $\theta$ is set by the burst definition rather than estimated from the likelihood, and is not counted as a parameter. Most analysis will be done for $\theta = 30$\,s as an approximation of the characteristic time for the decay of information value in a gameplay dialogue (an interpretation inspired by, and consistent with, Ref.~\cite{wu2010evidence}). We confirm the results for other $\theta$ values.

\paragraph{Reconstruction of the full distribution.}
To test whether the two regimes suffice to explain the aggregate timing statistics, we compare the survival function implied by the fitted two-regime model,
\begin{equation}
 S_\tau(x)=
 \begin{cases}
 1-\hat p_w\,\dfrac{F_w(x\mid\hat{\boldsymbol\phi}_w)}{F_w(\theta\mid\hat{\boldsymbol\phi}_w)}, & 0<x\le\theta,\\[2.5ex] (1-\hat p_w)\,\dfrac{S_b(x\mid\hat{\boldsymbol\phi}_b)}{S_b(\theta\mid\hat{\boldsymbol\phi}_b)},
 & \theta<x,
 \end{cases}
 \label{eq:two-regime-ccdf}
\end{equation}
with the empirical CCDF of $\mathcal{T}$, without further fitting. Because $\hat p_w=n_w/n$, the model matches the empirical distribution exactly at $x=\theta$ by construction; the test therefore concerns the shape of the distribution on either side of the threshold. We summarise agreement by the distance $D$ and compare it with that of the best single-family fit from Section~\ref{sec:H1}.

\paragraph{Robustness to the threshold.}
For each $\theta\in\{10,20,30,45,60\}$\,s we repeat the classification, the regime fits and the reconstruction test, and record $\hat p_w$, the selected families and their parameters. With truncated fits, a genuine within-burst regime should give estimates of $\boldsymbol\phi_w$ that are stable as $\theta$ varies, provided $\theta$ lies above the bulk of the within-burst component and below the bulk of the between-burst component. Systematic drift with $\theta$ would indicate that the split does not coincide with a change in dynamics.

\subsection{Testing H3: distinct process for conversation initiation}
\label{sec:H3}

Under H3, the first message is produced by a distinct initiation mechanism, so that $T_1$ does not follow the distribution of subsequent inter-event times, $f_1\neq f_\tau$. In the terminology of renewal theory, the chat sequence is a modified rather than an ordinary renewal process~\cite{cox1962renewal}.

\paragraph{Models for the first-chat time.}
First-chat times are bounded by the match duration, and analyses of first events within finite observation windows show that ignoring such bounds can distort conclusions about the tail of the distribution~\cite{edwards2007revisiting}. We therefore fit the exponential, lognormal and Weibull families both without truncation and with match-specific right truncation at $T_m$, maximizing
\begin{equation}
 \ell=\sum_{m}\Big[\ln f(T_{1,m}\mid\boldsymbol\phi)-\ln F(T_m\mid\boldsymbol\phi)\Big],
 \label{eq:T1-truncated}
\end{equation}
the log-likelihood of Eq.~\eqref{eq:truncated} with $a=0$ and $b=T_m$. Truncation accounts for the fact that a first message is observed only if it occurs before the match ends.

\paragraph{Hazard of initiation.}
The form of $f_1$ determines how the propensity to start communicating changes during a match, as described by the hazard $h(t)=f_1(t)/S_1(t)$. The exponential has a constant hazard. The Weibull hazard,
\begin{equation}
 h(t)=\frac{k}{\lambda}\left(\frac{t}{\lambda}\right)^{k-1},
 \label{eq:weibull-hazard}
\end{equation}
decreases for $k<1$, is constant for $k=1$ and increases for $k>1$, while the lognormal hazard first rises and then falls. The likelihood-ratio test of exponential against Weibull therefore tests whether the hazard of initiation is constant, and the sign of $\hat k-1$ gives the direction of any change.

\paragraph{Comparison with post-initiation dynamics.}
We test H3 against the null hypothesis of Eq.~\eqref{eq:H1}, that $T_1$ and $\tau$ share one distribution, in three ways. (i) We compare the families selected for $\mathcal{T}_1$, for $\mathcal{T}$ and for the two burst regimes. (ii) Within a family, we compare a model in which $\mathcal{T}_1$ and $\mathcal{T}$ share parameters with one in which they have separate parameters, using
\begin{equation}
 \Lambda_{\mathrm{H3}}
 =2\Big[\ell(\mathcal{T}_1\mid\hat{\boldsymbol\phi}_1) +\ell(\mathcal{T}\mid\hat{\boldsymbol\phi}_\tau) -\ell(\mathcal{T}_1\cup\mathcal{T}\mid\hat{\boldsymbol\phi}_0)\Big],
 \label{eq:homogeneity}
\end{equation}
where $\hat{\boldsymbol\phi}_1$, $\hat{\boldsymbol\phi}_\tau$ and $\hat{\boldsymbol\phi}_0$ are fitted to $\mathcal{T}_1$, to $\mathcal{T}$ and to the pooled sample, respectively. Under the null, $\Lambda_{\mathrm{H3}}$ is asymptotically $\chi^2_K$. Because H1 specifies identical untruncated distributions, this test uses untruncated fits. (iii) Since (ii) compares $T_1$ only with single-family models, we also apply a two-sample Kolmogorov--Smirnov test to $\mathcal{T}_1$ and $\mathcal{T}$, which compares $T_1$ with the empirical distribution of inter-event times, whatever model describes it. H3 is supported if $T_1$ and $\tau$ differ in family or in parameters.

\paragraph{Three-phase model.}
If H2 and H3 both hold, the match likelihood, Eq.~\eqref{eq:renewal-likelihood}, is obtained by taking $f_1$ as the best-fitting model for first-chat times and $f_\tau$ as the two-regime density of Eq.~\eqref{eq:two-regime}. The resulting model has three phases: the initiation of communication, rapid exchanges within bursts, and long silences between bursts.

\begin{SCfigure*}[0.5]
 \includegraphics[width=\linewidth]{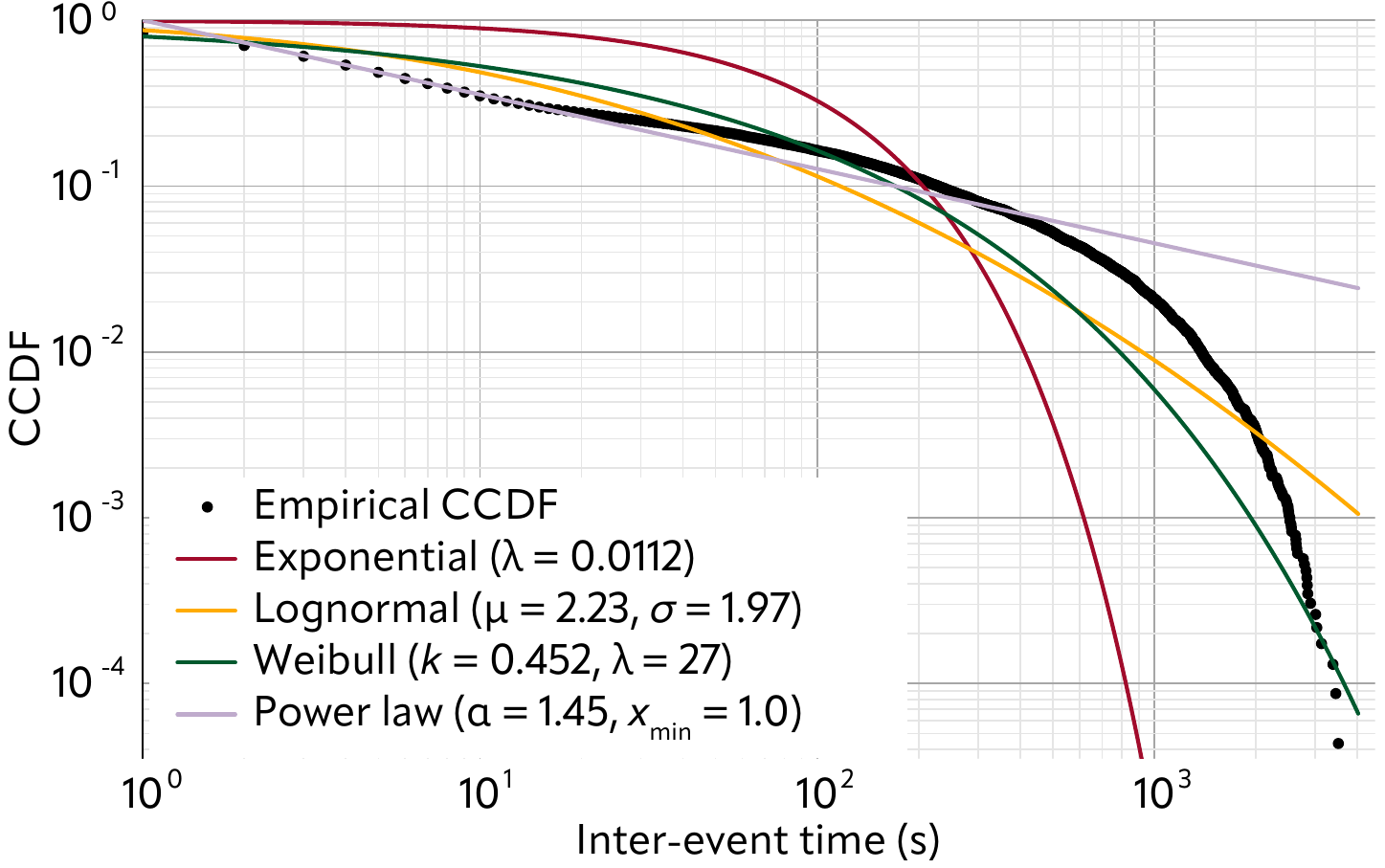}
 \caption{CCDF and fits to functions for all inter-event times for Captains Mode. This figure is in log-log scale as opposed to the others. It is also the only figure showing a power-law fit, mostly to emphasize how poor a fit it is for our data (in contrast to many other papers observing power-law interevent times~\cite{karsai_book}).}
 \label{fig:all_ccdf}
\end{SCfigure*}

\begin{figure*}[htbp!]
 \centering
 \includegraphics[width=\textwidth]{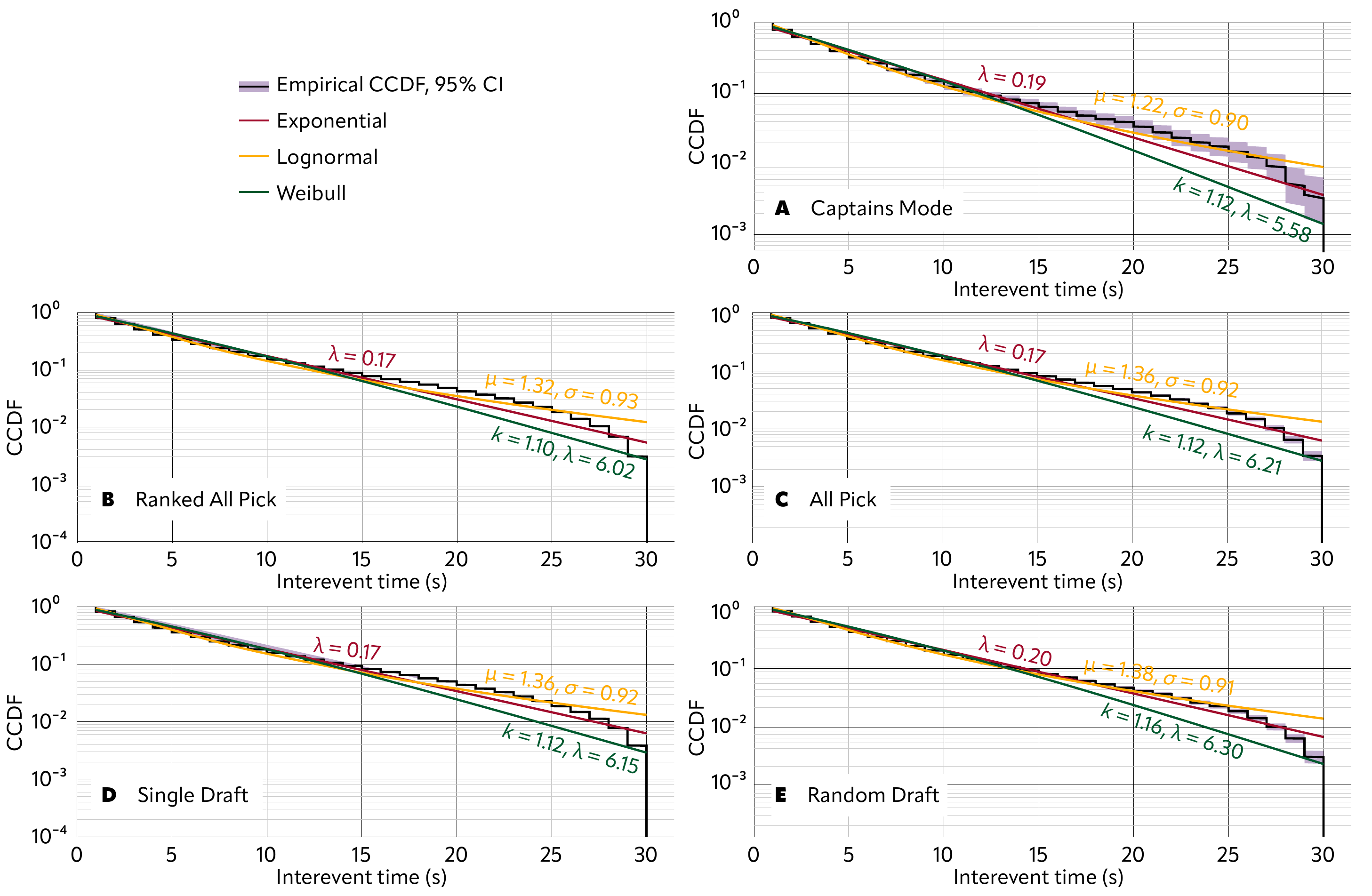}
 \caption{CCDF for the within-burst interevent times, $\tau$, for all game modes, with fitted exponential, lognormal, and Weibull distributions. The time axis is linear. The threshold is $\tau < \theta = 30$s.}
 \label{fig:within}
\end{figure*}

\begin{figure*}[htbp!]
 \centering
 \includegraphics[width=\textwidth]{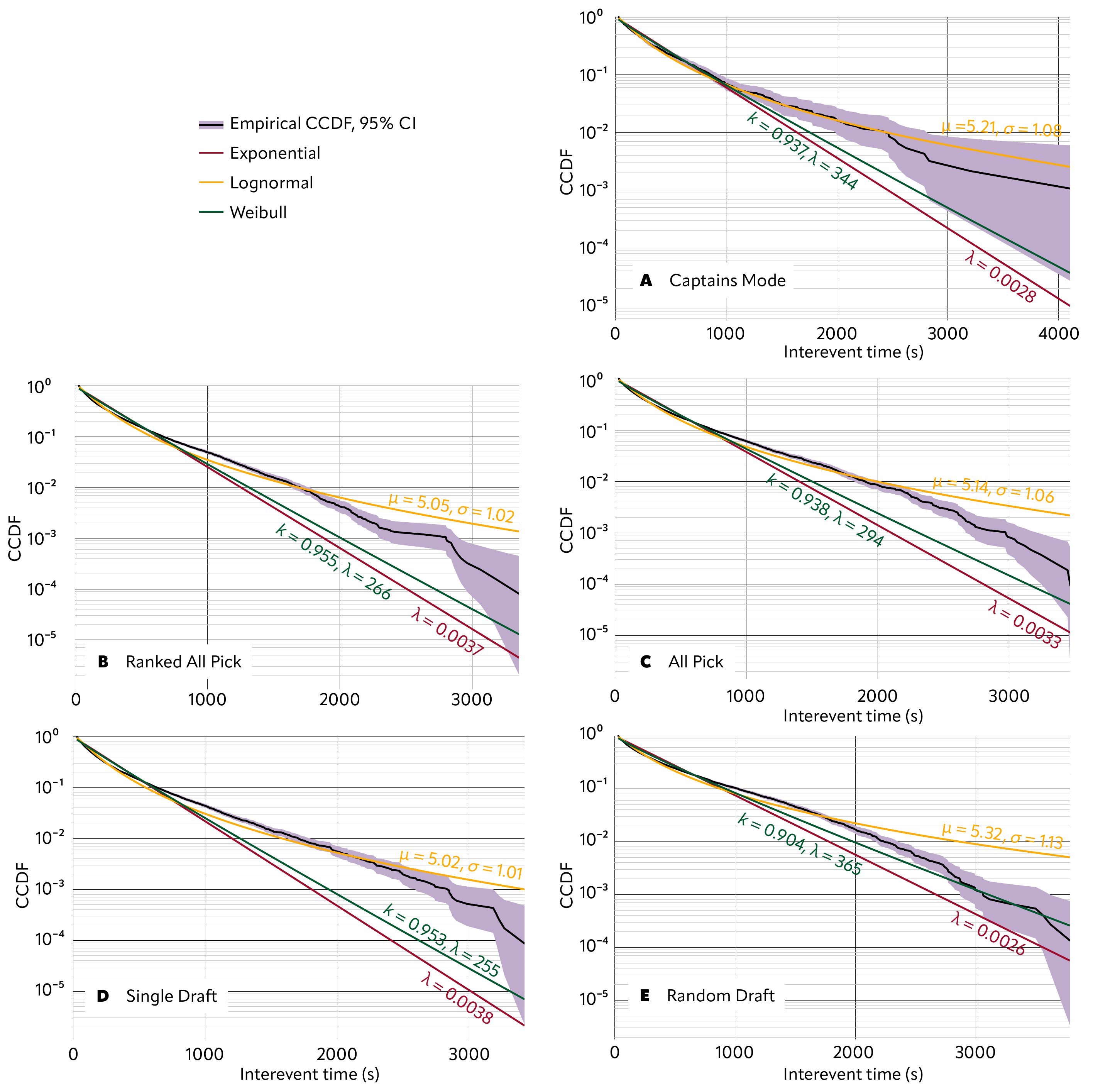}
 \caption{CCDF for the between-burst interevent times, $\tau$, for all game modes, with fitted exponential, lognormal, and Weibull distributions. The time axis is linear. The threshold is $\tau \geq \theta = 30$s.}
 \label{fig:between}
\end{figure*}

\begin{figure*}[htbp!]
 \centering
 \includegraphics[width=\textwidth]{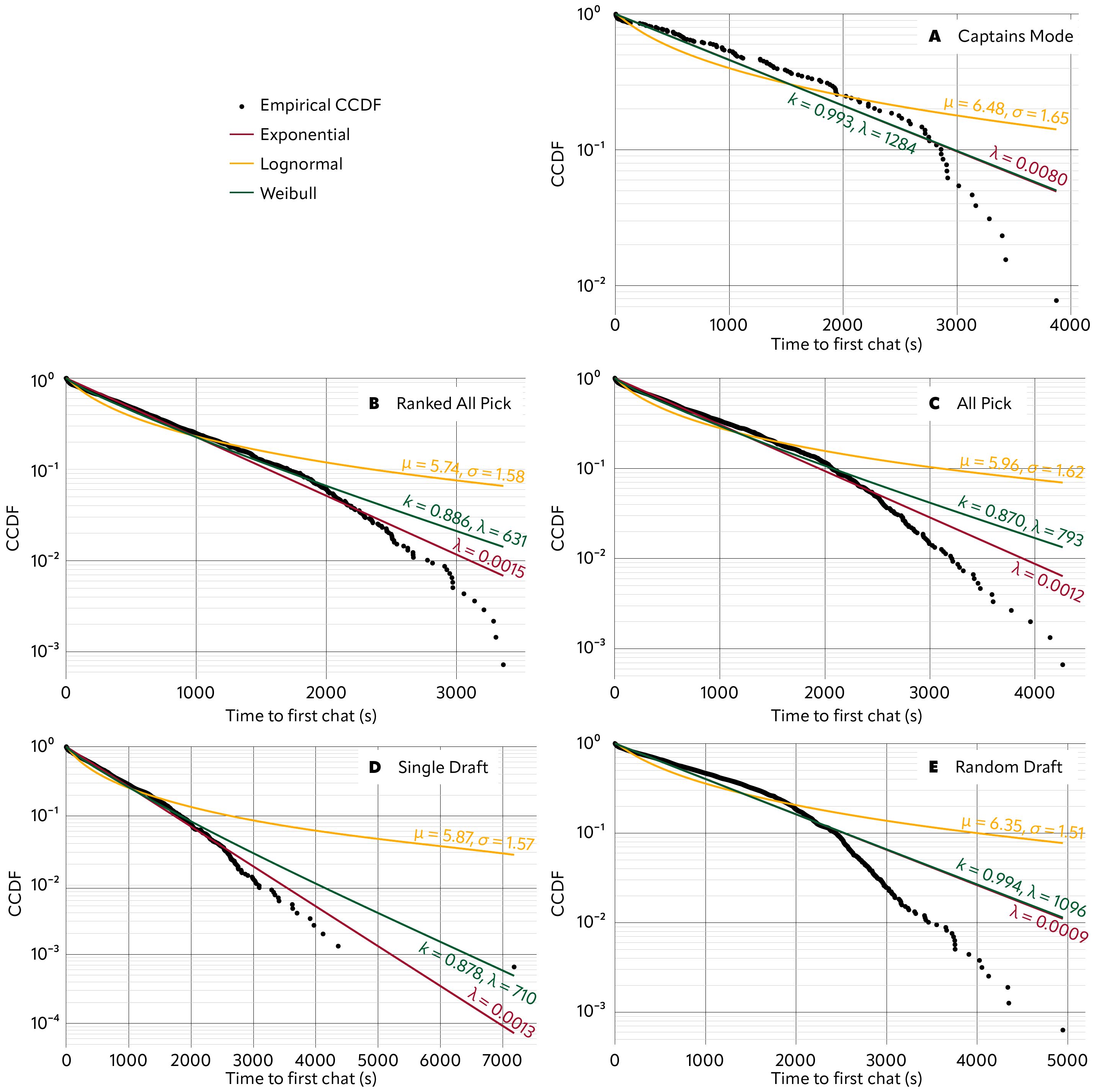}
 \caption{CCDF for the time to first chat, $T_1$, for all game modes, with fitted exponential, lognormal, and Weibull distributions. The time axis is linear.}
 \label{fig:first}
\end{figure*}

\section{Results}

\label{sec:results}

We report the results in the order of the hypotheses: H1--3, followed by a comparison of game modes (Section~\ref{sec:res-modes}). Results that depend on the burst classification refer to $\theta=30$\,s unless stated otherwise.

\subsection{H1: single-regime renewal process}
\label{sec:res-H1}

\paragraph{Single-family fits.}
Table~\ref{tab:H1} compares the exponential, lognormal, and Weibull fits to the pooled inter-event times $\mathcal{T}$ of each game mode. The exponential is rejected in all five modes: the lognormal and Weibull achieve dramatically lower AIC and BIC values, and the likelihood-ratio test of exponential against Weibull overwhelmingly favors the Weibull (all $p<10^{-15}$). The differences are large; for Ranked All Pick, for example, the AIC of the exponential exceeds that of the lognormal by more than 70{,}000. Inter-event times in Dota~2 therefore do not arise from a homogeneous Poisson process. They show heavy-tailed structure, with long-range variability that is inconsistent with memoryless dynamics, and this structure is stable across modes. In Captains Mode, the fitted Weibull shape is $\hat k=0.45$ (Fig.~\ref{fig:all_ccdf}), far below the value $k=1$ of the exponential.

The lognormal has the lowest AIC and BIC in every mode, ahead of the Weibull by 6{,}695 (Captains Mode) to 12{,}195 (Ranked All Pick) AIC units. Both capture the slowly decaying empirical CCDF far better than the exponential, but neither reproduces its shape. In Captains Mode, the lognormal lies above the empirical CCDF for gaps between a few seconds and about \,s and below it from about 40\,s to $2\times10^{3}$\,s (Fig.~\ref{fig:all_ccdf}), a pattern consistent with the pooling of two time scales.

\paragraph{Power law.}
Since much of the literature on human dynamics has centred on power-law distributions~\cite{karsai_book}, Fig.~\ref{fig:all_ccdf} also shows a power-law fit. Using the method of Ref.~\cite{clauset2009powerlaw}, he power-law hypothesis is strongly rejected in all game modes, and the power law fits worse than lognormal but better than exponential in tail. We do not consider it further.

\paragraph{Assessment of H1.}
Rejecting the exponential rules out a homogeneous Poisson process, but not H1 itself, which allows any single renewal distribution (Section~\ref{sec:H1}). H1 fails both of its remaining tests, however. The two-regime model is preferred over every single-family model for $\mathcal{T}$ (Section~\ref{sec:res-H2}), and the first-chat time $T_1$ follows a different distribution from the inter-event times (Section~\ref{sec:res-H3}). We therefore reject H1.

\begin{table*}
\caption{Model comparison for the pooled inter-event times $\mathcal{T}$ (H1). Lower AIC and BIC indicate a better fit; the lowest value in each row is shown in bold.}
\label{tab:H1}
\centering
\begin{tabular}{lrrrrrr}
\toprule
 & \multicolumn{3}{c}{AIC} & \multicolumn{3}{c}{BIC}\\
\cmidrule(lr){2-4}\cmidrule(lr){5-7}
Mode & Exp & Lognorm & Weibull & Exp & Lognorm & Weibull\\
\midrule
Captains Mode   & 252307 & \textbf{198892} & 206932 & 252315 & \textbf{198908} & 206948\\
Ranked All Pick & 448038 & \textbf{373735} & 385930 & 448047 & \textbf{373752} & 385947\\
All Pick        & 368214 & \textbf{308847} & 318136 & 368222 & \textbf{308863} & 318152\\
Single Draft    & 411079 & \textbf{345250} & 356588 & 411087 & \textbf{345268} & 356605\\
Random Draft    & 258078 & \textbf{213285} & 219979 & 258086 & \textbf{213301} & 219995\\
\bottomrule
\end{tabular}
\end{table*}

\subsection{H2: two-regime burst structure}
\label{sec:res-H2}

\paragraph{Burst classification.}
We fixed the burst threshold at $\theta=30$\,s in all modes; the robustness analysis below identifies it as a stable and interpretable partition between short and long gaps. At this threshold, 70--75\% of all gaps fall within bursts ($\hat p_w=0.696$--$0.752$; Table~\ref{tab:H2}).

\paragraph{Within-burst gaps.}
In every mode, within-burst gaps are best described by a lognormal distribution (Table~\ref{tab:H2}, Fig.~\ref{fig:within}), with $\mu_w=1.244$--$1.542$ and $\sigma_w=0.875$--$0.927$, which corresponds to a typical within-burst gap of $e^{\mu_w}\approx3.4$--$4.0$\,s. The exponential is decisively outperformed by the lognormal; in Captains Mode, for example, the lognormal improves on it by $\Delta\mathrm{AIC}\approx 3{,}391$. This indicates structured conversational timing rather than random, Poisson-like message emission. The Weibull improves on the exponential, as confirmed by highly significant likelihood-ratio tests, but does not approach the fit quality of the lognormal. Its fitted shape is slightly above one within bursts ($\hat k=1.08$--$1.23$; Fig.~\ref{fig:within}), so short gaps are rarer than under a Poisson process. This is consistent with the minimum time needed to read and answer a message.

\paragraph{Between-burst gaps.}
Between-burst gaps are also best described by a lognormal distribution in every mode (Table~\ref{tab:H2}, Fig.~\ref{fig:between}). They are substantially longer and more variable than within-burst gaps, with $\mu_b=5.016$--$5.351$ (a typical silence of $e^{\mu_b}\approx151$--$211$\,s) and $\sigma_b=0.998$--$1.119$, reflecting prolonged and heterogeneous periods of silence. The lognormal again substantially outperforms the exponential and Weibull distributions according to AIC and BIC. Here the fitted Weibull shape lies below one ($\hat k=0.906$--$0.969$), and both the exponential and Weibull fall below the empirical CCDF beyond about $10^{3}$\,s (Fig.~\ref{fig:between}). Memorylessness is therefore rejected at both short and long time scales.

Table~\ref{tab:H2} lists the sample sizes and parameters for each mode. The values for Random Draft are slightly shifted relative to the other modes but remain within a narrow range, reinforcing the cross-mode stability of the two-regime structure.

\paragraph{Reconstruction of the full distribution.}
Combining the within-burst and between-burst fits with their empirical weights, Eq.~\eqref{eq:two-regime-ccdf}, without further fitting yields a distribution that accurately reproduces the empirical CCDF of all inter-event times in every game mode (Supplementary Information). Its Kolmogorov--Smirnov distance from the data is smaller than that of the best single-family fit. The burst structure is therefore sufficient to explain the aggregate timing statistics without additional latent states or ad hoc corrections.

\paragraph{Robustness to the threshold.}
All principal findings remain stable for burst thresholds from 10\,s to 60\,s (Supplementary Information). The relative sizes of the within-burst and between-burst samples vary with $\theta$, but the selected families and the parameter estimates remain qualitatively unchanged. The two-regime structure therefore reflects intrinsic, multi-scale communication dynamics rather than the choice of threshold.

\paragraph{Assessment of H2.}
Despite substantial differences in drafting rules, matchmaking incentives and competitive stakes, all five game modes show the same temporal structure. Inter-event times separate into rapid within-burst exchanges, whose gaps are narrowly distributed ($\sigma_w\approx0.9$), and longer, more variable silences between bursts. Both regimes are lognormal, the exponential is rejected in both, and the Weibull improves on the exponential but never outperforms the lognormal. The two regimes are statistically distinct, the two-regime model reconstructs the full distribution, and the structure is robust to the threshold. It is therefore not an artifact of aggregation or threshold choice but a stable, reproducible signature of group communication, and H2 is supported.

\begin{table*}
\caption{Two-regime model of the inter-event times (H2) for $\theta=30$\,s.
Both regimes are lognormal, with parameters $(\mu_w,\sigma_w)$ within
bursts and $(\mu_b,\sigma_b)$ between bursts; $n_w$ and $n_b$ are the
numbers of within-burst and between-burst gaps,
$\hat p_w=n_w/(n_w+n_b)$ is the within-burst weight of
Eq.~\eqref{eq:two-regime}, and $n_{\mathrm{all}}$ is the number of
inter-event times in the pooled sample.
H1 and H2 now use the same positive in-game gap sample, so
$n_{\mathrm{all}}=n_w+n_b$ in every mode.}
\label{tab:H2}
\centering
\begin{tabular}{lrrrrrrrr}
\toprule
Mode & $n_{\mathrm{all}}$ & $n_w$ & $n_b$ & $\hat p_w$
     & $\mu_w$ & $\sigma_w$ & $\mu_b$ & $\sigma_b$\\
\midrule
Captains Mode   & 22{,}965 & 17{,}263 & 5{,}702  & 0.752 & 1.244 & 0.927 & 5.220 & 1.100\\
Ranked All Pick & 41{,}449 & 29{,}702 & 11{,}747 & 0.717 & 1.405 & 0.925 & 5.072 & 1.013\\
All Pick        & 33{,}013 & 22{,}988 & 10{,}025 & 0.696 & 1.479 & 0.909 & 5.156 & 1.047\\
Single Draft    & 38{,}446 & 27{,}575 & 10{,}871 & 0.717 & 1.433 & 0.916 & 5.016 & 0.998\\
Random Draft    & 22{,}260 & 15{,}585 & 6{,}675  & 0.700 & 1.542 & 0.875 & 5.351 & 1.119\\
\bottomrule
\end{tabular}
\end{table*}

\subsection{H3: distinct process for conversation initiation}
\label{sec:res-H3}

\paragraph{Models for the first-chat time.}
The first message is sent before any conversational burst has formed and within a horizon bounded by the match duration. In a similar setting, analyses of initial movement events in animals showed that apparent heavy tails can vanish once boundary effects and alternative distributions are accounted for~\cite{edwards2007revisiting}. We therefore analyze $T_1$ separately from the later gaps. Table~\ref{tab:T1} and Fig.~\ref{fig:first} compare the exponential, lognormal, and Weibull fits. In all five modes, the exponential and Weibull fit far better than the lognormal, which has an AIC 433--693 units above the best model. The initial waiting time until the first message is therefore best fitted by Weibull and differs from the subsequent inter-event times. In all modes, the empirical CCDF falls more steeply than the fits beyond about 2{,}000--3{,}000\,s (Fig.~\ref{fig:first}), consistent with right truncation by the end of the match. Fits with match-specific truncation, Eq.~\eqref{eq:T1-truncated}, are reported in the Supplementary Information and truncation does change the model ranking and $\hat{k}$. Truncation makes minor changes to the model ranking and $\hat k$ but does not change the conclusions (Table S5 in the Supplementary Information).

\paragraph{Hazard of initiation.}
The exponential and Weibull fits are much closer to each other than to the lognormal, and the fitted Weibull shape lies close to one in all modes ($\hat k=0.775$--$0.892$; Fig.~\ref{fig:first}). In Captains Mode and Random Draft, the Weibull improves on the exponential ($\hat k=0.820$ and $0.892$; $\Lambda=1.46$ and $0.08$, $p=0.23$ and $0.78$), and both AIC and BIC prefer the Weibull, so the hazard of initiation decreases. In Ranked All Pick, All Pick and Single Draft, $\hat k=0.775$, $0.784$ and $0.878$ is significantly below one ($\Lambda=123.8$--$211.8$, $p<10^{-9}$), and both AIC and BIC prefer the Weibull. Because each match contributes a single first-chat time, these tests are not affected by the within-match dependence discussed in Section~\ref{sec:framework}. By Eq.~\eqref{eq:weibull-hazard}, the fitted shapes means that the untruncated hazard falls by about 30-50 percentage between the first and thirtieth minute of the match. Over the same time range, the shape $\hat k=0.45$ fitted to the inter-event times of Captains Mode (Fig.~\ref{fig:first}) implies a fall of more than 80\%.

The hazard of initiation is therefore approximately decreases in untruncated fits, and $T_1$ is well approximated by a near-Poisson process. This indicates that before the first message, no burst-like mechanism is operating.

\paragraph{Comparison with post-initiation dynamics.}
The first-chat time differs from the subsequent inter-event times in functional form, in time scale, and in direct tests. (i)~The ranking of the families is reversed: the lognormal, which fits $\mathcal{T}$ and both burst regimes best (Tables~\ref{tab:H1} and~\ref{tab:H2}), fits $T_1$ worst, whereas the exponential, which describes $T_1$ nearly as well as the Weibull, trails the lognormal on $\mathcal{T}$ by 44{,}794 to more than 70{,}000 AIC units. (ii)~The median first-chat time implied by the Weibull fits, $\lambda(\ln2)^{1/k}\approx 327$--$622$\,s, is 2 to 3 times the typical between-burst silence, $e^{\mu_b}\approx151$--$211$\,s, and more than a hundred times the typical within-burst gap. The first chat therefore belongs to neither regime and should not be expected to show two-regime behavior. (iii)~The likelihood-ratio test of a shared parameter set, Eq.~\eqref{eq:homogeneity}, and the two-sample Kolmogorov--Smirnov test both reject equality of the distributions of $T_1$ and $\tau$ in every mode (Supplementary Information). H3 is therefore supported, and the second implication of H1 fails (Section~\ref{sec:res-H1}).

These results show that the two-regime structure is not an intrinsic property of the start of a match but emerges during ongoing interaction. The start of a match behaves approximately like a simple Poisson process,
and heavy-tailed, bursty dynamics appear only after players begin communicating. Silence at the beginning of matches is unstructured, while bursty communication is a dynamic property of active chat sequences.

\paragraph{Three-phase model.}
Combining the results for H2 and H3, the match likelihood, Eq.~\eqref{eq:renewal-likelihood}, takes $f_1$ to be exponential (Captains Mode, Random Draft) or Weibull with $\hat k=0.775-0.892$ in all modes, and $f_\tau$ to be the two-regime lognormal density of Eq.~\eqref{eq:two-regime} with the parameters of Table~\ref{tab:H2}. The three phases operate on separate time scales: initiation after a median of several minutes with a decreasing untruncated hazard, exchanges within bursts separated by a few seconds, and silences between bursts lasting a few minutes.

\begin{table*}
\caption{Model comparison for the first-chat times $T_1$ (H3); $n_1$ is the number of first-chat times. Lower AIC and BIC indicate a better fit; the lowest value in each row is shown in bold. $\Lambda$ is the likelihood-ratio statistic of the exponential against the Weibull ($\chi^2_1$ under a constant hazard), computed from the unrounded log-likelihoods.}
\label{tab:T1}
\centering

\begin{tabular}{lrrrrrrrrl}
\toprule
 & & \multicolumn{3}{c}{AIC} & \multicolumn{3}{c}{BIC} & & \\
\cmidrule(lr){3-5}\cmidrule(lr){6-8}
Mode & $n_1$ & Exp & Lognorm & Weibull
     & Exp & Lognorm & Weibull & $\Lambda$ & $p$\\
\midrule
Captains Mode   & 1913 & 29780 & 30275 & \textbf{29667}
                & 29786 & 30286 & \textbf{29678} & 115.35 & $6.6\times10^{-27}$\\
Ranked All Pick & 1963 & 29036 & 29259 & \textbf{28826}
                & 29041 & 29270 & \textbf{28837} & 211.81 & $5.5\times10^{-48}$\\
All Pick        & 1887 & 28548 & 28829 & \textbf{28368}
                & 28554 & 28840 & \textbf{28379} & 182.44 & $1.4\times10^{-41}$\\
Single Draft    & 1934 & 29023 & 29369 & \textbf{28901}
                & 29028 & 29380 & \textbf{28912} & 123.80 & $9.3\times10^{-29}$\\
Random Draft    & 1919 & 30284 & 30942 & \textbf{30249}
                & 30290 & 30953 & \textbf{30260} & 37.29 & $1.0\times10^{-9}$\\
\bottomrule
\end{tabular}
\end{table*}

\subsection{Differences across game modes}
\label{sec:res-modes}

The game modes share the same temporal structure but differ in tempo. The within-burst location parameter ranges from $\mu_w=1.244$ in Captains Mode to $1.542$ in All Pick (Table~\ref{tab:H2} and Fig.~\ref{fig:within}). The corresponding median response times, $e^{\mu_w}\approx3.5$\,s and $4.4$\,s, differ by approximately 21\%, with Captains Mode showing faster within-burst communication. Bootstrap confidence intervals confirm that these differences in $\mu_w$ are statistically significant (Supplementary Information). The within-burst variability, in contrast, is consistent across modes ($\sigma_w\approx0.9$), which suggests similar burstiness structures but different tempos. Between-burst silences and initiation times vary more across modes: the typical between-burst gap $e^{\mu_b}$ ranges from about 151\,s (Single Draft) to 211\,s (Random Draft), and the Weibull scale of $T_1$ from 525\,s (Ranked All Pick) to 938\,s (Captains Mode) (Fig.~\ref{fig:between}).

\section{Summary and conclusion}\label{sec:conclusion}

Team chat in Dota~2 is not generated by a single stochastic process. Of the three hypotheses we tested, the first is rejected, and the other two are supported. A single renewal process (H1) fails: the exponential is rejected by a wide margin in every game mode, and even the best single family, the lognormal, is outperformed by a model with two regimes. A two-regime burst structure (H2) describes the gaps after the first message: exchanges within bursts and silences between them follow lognormal distributions whose typical values differ by a factor of 36--53, and together they reproduce the full inter-event-time distribution. The first message follows its own process (H3): the time to the first chat is light-tailed and close to exponential, unlike every later gap. Team chat is therefore best described by three phases, namely initiation, exchange within bursts, and silence between bursts, each with its own time scale and statistical signature. All five game modes share this structure.

The first message arrives after a median of about 5.5 to 10.4 minutes, 2 to 3 times the typical silence between later bursts. Its hazard decreases in all modes, by about 31-53 percentage over the first half hour. In Captains Mode and Random Draft it is indistinguishable from constant, and in Ranked All Pick, All Pick and Single Draft it declines by about one third over the first half hour. The modes with a declining hazard are also those in which teams start to chat earliest (medians of 5.5--6.6 minutes, against 8.6--10.4 minutes in Captains Mode and Random Draft). A declining hazard does not require a mechanism that discourages communication as silence persists. It also arises from differences between teams, because a mixture of exponential distributions has a decreasing hazard: teams with a high propensity to chat leave the pool of silent teams first. Whatever its origin, the departure from a constant hazard is small compared with that of the subsequent inter-event times, and nothing in the opening minutes of a match resembles the burst dynamics that follow. This is consistent with first messages being prompted by events in the game rather than by the momentum of an ongoing conversation.

Many teams in these modes are temporary groups of strangers who must coordinate within minutes~\cite{kou2014playing}. In swift-starting teams, the structure of early interaction predicts effectiveness~\cite{zijlstra2012setting}. That many Dota~2 teams play for several minutes before anyone writes suggests that early coordination relies on other channels, such as the shared view of the game~\cite{gergle2004language} and non-verbal pings~\cite{leavitt2016ping}, rather than on text. Who sends the first message is also a group-level question. In online chat groups, requests for help are answered more slowly as the group grows, an effect that nearly disappears when a specific person is addressed by name~\cite{markey2000bystander}. Whether a similar diffusion of responsibility delays the first message in a team could be tested with data on individual players.

Within bursts, consecutive messages are separated by a few seconds ($e^{\mu_w}\approx3.5$--$4.7$\,s), with a narrow lognormal distribution. In spoken conversation, gaps between turns are of the order of 200\,ms across languages~\cite{stivers2009universals}. The gaps in text chat are an order of magnitude longer because each message must be read, composed, and typed. Its composition is also invisible to the other participants until it is posted, so turn-taking in chat departs from the model developed for spoken conversation~\cite{sacks1974simplest,garcia1999eyes}. The Weibull shape above one within bursts ($\hat k=1.08$--$1.23$) is consistent with such a minimum production time. Two properties of group conversation affect the interpretation of these gaps. First, when several participants could speak next, the observed gap is set by the fastest of them, which shortens transition times in groups compared with dyads~\cite{holler2021competition}. Second, in multi-party text chat, consecutive messages need not belong to the same exchange: messages appear in the order they are posted, so replies often appear separated from what they answer, and several threads can interleave~\cite{herring1999interactional}. Within-burst gaps are therefore a property of the team rather than individual response latencies. Group size matters as well. Five-person groups have been found to discuss interactively, as a dialogue, whereas ten-person groups behave as a sequence of monologues~\cite{fay2000group}, and in very large chats, rising message rates turn conversation into cacophony~\cite{nematzadeh2019information}. Teams of five players that exchange a few tens of messages per match lie at the conversational end of this range.

Between bursts, silences typically last a few minutes ($e^{\mu_b}\approx151$--$211$\,s) and vary more than gaps within bursts. Unlike conversation in a meeting, chat in Dota~2 competes with the task itself. Typing during fast-paced play is distracting~\cite{kou2014playing}, and players can coordinate through pings, whose use is related to performance in a concave way that is consistent with a cost of interruptions~\cite{leavitt2016ping}, and through the shared visual state of the game, which reduces the need for explicit verbal grounding~\cite{gergle2004language}. Teams under stress are known to shift from explicit to implicit coordination~\cite{entin1999adaptive}, and team processes have been described as alternating between action phases, devoted to the task, and transition phases, devoted to planning and evaluation~\cite{marks2001temporally}. The alternation of bursts and silences fits this picture: bursts may mark moments when the game allows or requires explicit coordination, and silences mark the periods of play in between. Testing this interpretation requires aligning chat with game events, which is beyond the present analysis.

Pooled over a match, inter-event times are heavy-tailed, but not because of a single scale-free mechanism. The power law fits worse than any other candidate distribution, to the point that even liberal interpretations of scale-freeness cannot claim our chat supports such a picture~\cite{holme2019rare}. Instead, the pooled distribution is reconstructed from two lognormal regimes. We may speculate that this reflects switching between a small number of activity states~\cite{malmgren2008poissonian,okada2020long}, rather than from priority-queue dynamics that generate power laws~\cite{barabasi2005origin}, corresponding to bimodal distributions with distinct short- and long-time regimes reported for text messages and e-mail~\cite{wu2010evidence}. In mixture models of this kind, each state is usually taken to be Poisson process~\cite{malmgren2008poissonian,okada2020long}. Here, neither state is memoryless, both regimes are lognormal, and the exponential is rejected in each. A lognormal distribution is the expected outcome when many independent factors combine multiplicatively~\cite{limpert2001lognormal}, as the durations of reading, composing and typing and the competing demands of the game plausibly do.

The game modes share the same structure but differ in tempo. Within bursts, Captains Mode has a median gap of 21\% shorter than All Pick, with the same spread. Between bursts and before the first message, the modes differ more, with typical silences from about 2.5 to 3.4 minutes and median initiation times from about 7 to 15 minutes. Because the modes differ at once in drafting rules, matchmaking, and competitive stakes, the present data cannot attribute these differences to a single factor. The near-constant forms of the within-burst distribution, together with its shifting location, suggests that the game rules (and, consequently, the demographics of players) set the tempo of team communication but not its organization.

Our analysis has several limitations. First, the renewal model treats successive gaps as independent. In many systems, the sizes of bursts reveal correlations between consecutive inter-event times~\cite{karsai2012universal,goh2008burstiness} that a renewal description cannot capture. Measuring such memory, for example with the memory coefficient~\cite{goh2008burstiness} or the distribution of burst sizes~\cite{karsai2012universal}, would test whether bursts are more than runs of short gaps. Second, we treated all messages in a match as one sequence, without distinguishing senders or conversational threads. Given that exchanges interleave in multi-party chat~\cite{herring1999interactional}, analyses per player and per thread would separate individual response latencies from the timing of the group. Third, the observation window is bounded by the match. First-chat times are right-truncated, and we censored and excluded the final interval of each match; finite windows of this kind can bias estimates of long gaps and the tail of the distribution~\cite{kivela2015estimating,edwards2007revisiting}. Fourth, text chat is only one of several channels. Pings, voice and the shared view of the game are not observed, so a silence in the chat does not imply an absence of coordination. Finally, bursts were defined by a fixed threshold, although the results are robust for thresholds between 10 and 60\,s.

Beyond games, our results show that many-to-many communication within a finite task horizon produces structured, multi-scale timing that departs from both the Poisson process and the power law. The time scales identified here, seconds within exchanges and minutes between them, provide a baseline for predictive models of team coordination and for detecting disengagement or communication breakdowns, such as unusually long silences or a shift from conversation to cacophony~\cite{nematzadeh2019information}. They also apply to artificial agents that take part in group conversation and must decide not only what to say but when to say it~\cite{skantze2021turn}. We expect more research on minimal mechanisms generating the observed distributions.

\section*{Data availability}
The data used in this study are available at \url{https://github.com/jin-awoo/bursty/blob/main/matches.csv}.

\bibliographystyle{abbrv}
\bibliography{bib}

@inproceedings{kou2014playing,
  author    = {Kou, Yubo and Gui, Xinning},
  title     = {Playing with strangers: Understanding temporary teams in {League of Legends}},
  booktitle = {Proceedings of the First ACM SIGCHI Annual Symposium on Computer-Human Interaction in Play (CHI PLAY '14)},
  year      = {2014},
  pages     = {161--169},
  publisher = {ACM},
  address   = {New York},
  doi       = {10.1145/2658537.2658538}
}

@article{zijlstra2012setting,
  author  = {Zijlstra, Fred R. H. and Waller, Mary J. and Phillips, Sybil I.},
  title   = {Setting the tone: Early interaction patterns in swift-starting teams as a predictor of effectiveness},
  journal = {Eur. J. Work Organ. Psychol.},
  year    = {2012},
  volume  = {21},
  number  = {5},
  pages   = {749--777},
  doi     = {10.1080/1359432X.2012.690399}
}

@article{gergle2004language,
  author  = {Gergle, Darren and Kraut, Robert E. and Fussell, Susan R.},
  title   = {Language efficiency and visual technology: Minimizing collaborative effort with visual information},
  journal = {J. Lang. Soc. Psychol.},
  year    = {2004},
  volume  = {23},
  number  = {4},
  pages   = {491--517},
  doi     = {10.1177/0261927X04269589}
}

@inproceedings{leavitt2016ping,
  author    = {Leavitt, Alex and Keegan, Brian C. and Clark, Joshua},
  title     = {Ping to win? {Non-verbal} communication and team performance in competitive online multiplayer games},
  booktitle = {Proceedings of the 2016 CHI Conference on Human Factors in Computing Systems (CHI '16)},
  year      = {2016},
  pages     = {4337--4350},
  publisher = {ACM},
  address   = {New York},
  doi       = {10.1145/2858036.2858132}
}

@article{markey2000bystander,
  author  = {Markey, Patrick M.},
  title   = {Bystander intervention in computer-mediated communication},
  journal = {Comput. Hum. Behav.},
  year    = {2000},
  volume  = {16},
  number  = {2},
  pages   = {183--188},
  doi     = {10.1016/S0747-5632(99)00056-4}
}

@article{stivers2009universals,
  author  = {Stivers, Tanya and Enfield, N. J. and Brown, Penelope and Englert, Christina and Hayashi, Makoto and Heinemann, Trine and Hoymann, Gertie and Rossano, Federico and de Ruiter, Jan Peter and Yoon, Kyung-Eun and Levinson, Stephen C.},
  title   = {Universals and cultural variation in turn-taking in conversation},
  journal = {Proc. Natl. Acad. Sci. USA},
  year    = {2009},
  volume  = {106},
  number  = {26},
  pages   = {10587--10592},
  doi     = {10.1073/pnas.0903616106}
}

@article{holler2021competition,
  author  = {Holler, Judith and Alday, Phillip M. and Decuyper, Caitlin and Geiger, Mareike and Kendrick, Kobin H. and Meyer, Antje S.},
  title   = {Competition reduces response times in multiparty conversation},
  journal = {Front. Psychol.},
  year    = {2021},
  volume  = {12},
  pages   = {693124},
  doi     = {10.3389/fpsyg.2021.693124}
}

@article{herring1999interactional,
  author  = {Herring, Susan},
  title   = {Interactional coherence in {CMC}},
  journal = {J. Comput. Mediat. Commun.},
  year    = {1999},
  volume  = {4},
  number  = {4},
  doi     = {10.1111/j.1083-6101.1999.tb00106.x}
}

@article{sacks1974simplest,
  author  = {Sacks, Harvey and Schegloff, Emanuel A. and Jefferson, Gail},
  title   = {A simplest systematics for the organization of turn-taking for conversation},
  journal = {Language},
  year    = {1974},
  volume  = {50},
  number  = {4},
  pages   = {696--735},
  doi     = {10.2307/412243}
}

@article{garcia1999eyes,
  author  = {Garcia, Angela Cora and Jacobs, Jennifer Baker},
  title   = {The eyes of the beholder: Understanding the turn-taking system in quasi-synchronous computer-mediated communication},
  journal = {Res. Lang. Soc. Interact.},
  year    = {1999},
  volume  = {32},
  number  = {4},
  pages   = {337--367},
  doi     = {10.1207/s15327973rls3204_2}
}

@article{fay2000group,
  author  = {Fay, Nicolas and Garrod, Simon and Carletta, Jean},
  title   = {Group discussion as interactive dialogue or as serial monologue: The influence of group size},
  journal = {Psychol. Sci.},
  year    = {2000},
  volume  = {11},
  number  = {6},
  pages   = {481--486},
  doi     = {10.1111/1467-9280.00292}
}

@article{barabasi2005origin,
  title     = {The origin of bursts and heavy tails in human dynamics},
  author    = {Barab{\'a}si, Albert-L{\'a}szl{\'o}},
  journal   = {Nature},
  volume    = {435},
  number    = {7039},
  pages     = {207--211},
  year      = {2005},
  doi       = {10.1038/nature03459}
}

@article{JOHANSEN2004286,
title = {Probing human response times},
journal = {Physica A},
volume = 338,
number = 1,
pages = {286-291},
year = 2004,
doi = {10.1016/j.physa.2004.02.054},
author = {Anders Johansen},
}

@article{JUSUP20221,
title = {Social physics},
journal = {Phys. Rep.},
volume = 948,
pages = {1-148},
year = 2022,
note = {Social physics},
doi = {10.1016/j.physrep.2021.10.005},
author = {Marko Jusup and Petter Holme and Kiyoshi Kanazawa and Misako Takayasu and Ivan Romi\'c and Zhen Wang and Sunčana Ge\v{c}ek and Tomislav Lipi\'c and Boris Podobnik and Lin Wang and Wei Luo and Tin Klanj\v{s}\v{c}ek and Jingfang Fan and Stefano Boccaletti and Matjaž Perc},
}

@article{vazquez2007impact,
  title     = {Impact of non-Poissonian activity patterns on spreading processes},
  author    = {V{\'a}zquez, Alexei and Oliveira, Jo{\~a}o G. and Dezs{\H{o}}, Zolt{\'a}n and Goh, Kwang-Il and Kondor, Imre and Barab{\'a}si, Albert-L{\'a}szl{\'o}},
  journal   = {Phys. Rev. Lett.},
  volume    = {98},
  number    = {15},
  pages     = {158702},
  year      = {2007},
  doi       = {10.1103/PhysRevLett.98.158702}
}

@article{goh2008burstiness,
  title     = {Burstiness and memory in complex systems},
  author    = {Goh, Kwang-Il and Barab{\'a}si, Albert-L{\'a}szl{\'o}},
  journal   = {Europhys. Lett.},
  volume    = {81},
  number    = {4},
  pages     = {48002},
  year      = {2008},
  doi       = {10.1209/0295-5075/81/48002}
}

@article{jo2012circadian,
  title     = {Circadian pattern and burstiness in human communication},
  author    = {Jo, Hang-Hyun and Pan, Raj Kumar and Kaski, Kimmo},
  journal   = {Phys. Rev. E},
  volume    = {85},
  number    = {6},
  pages     = {066101},
  year      = {2012},
  doi       = {10.1103/PhysRevE.85.066101}
}

@article{malmgren2008poissonian,
  title     = {Poissonian explanation for heavy tails in e-mail communication},
  author    = {Malmgren, R. Dean and Stouffer, Daniel B. and Motter, Adilson E. and Amaral, Lu{\'i}s A. Nunes},
  journal   = {Proc. Natl. Acad. Sci. USA},
  volume    = {105},
  number    = {47},
  pages     = {18153--18158},
  year      = {2008},
  doi       = {10.1073/pnas.0800332105}
}

@article{clauset2009powerlaw,
  title     = {Power-law distributions in empirical data},
  author    = {Clauset, Aaron and Shalizi, Cosma Rohilla and Newman, M. E. J.},
  journal   = {SIAM Rev.},
  volume    = {51},
  number    = {4},
  pages     = {661--703},
  year      = {2009},
  doi       = {10.1137/070710111}
}

@article{edwards2007revisiting,
  title     = {Revisiting {L{\'e}vy} flight search patterns of wandering albatrosses},
  author    = {Edwards, Andrew M. and Freeman, Mark P. and Breed, Greg A. and Jonsen, Ian D.},
  journal   = {Nature},
  volume    = {449},
  number    = {7165},
  pages     = {1044--1048},
  year      = {2007},
  doi       = {10.1038/nature06199}
}

@article{karsai2011small,
  title     = {Small but slow world: How network topology and burstiness slow down spreading},
  author    = {Karsai, M{\'a}rton and Kivel{\"a}, Mikko and Pan, Raj Kumar and Kaski, Kimmo and Kert{\'e}sz, J{\'a}nos and Barab{\'a}si, Albert-L{\'a}szl{\'o} and Saram{\"a}ki, Jari},
  journal   = {Phys. Rev. E},
  volume    = {83},
  number    = {2},
  pages     = {025102},
  year      = {2011},
  doi       = {10.1103/PhysRevE.83.025102}
}

@article{abney2018bursts,
  title     = {Using nonlinear dynamics to quantify temporal coordination in face-to-face interaction},
  author    = {Abney, Drew H. and Paxton, Alexandra and Dale, Rick and Kello, Christopher T.},
  journal   = {J. Exp. Psychol. Gen.},
  volume    = {147},
  number    = {8},
  pages     = {1101--1115},
  year      = {2018},
  doi       = {10.1037/xge0000391}
}

@article{wu2010evidence,
author = {Ye Wu  and Changsong Zhou  and Jinghua Xiao  and Jürgen Kurths  and Hans Joachim Schellnhuber },
title = {Evidence for a bimodal distribution in human communication},
journal = {Proc. Natl. Acad. Sci. USA},
volume = {107},
number = {44},
pages = {18803-18808},
year = {2010},
doi = {10.1073/pnas.1013140107},
}

@article{miritello2011dynamical,
  title   = {Dynamical strength of social ties in information spreading},
  author  = {Miritello, Giovanna and Moro, Esteban and Lara, Rubén},
  journal = {Phys. Rev. E},
  volume  = {83},
  number  = {4},
  pages   = {045102},
  year    = {2011},
  doi = {10.1103/PhysRevE.83.045102}
}

@article{eckmann2004entropy,
  title   = {Entropy of dialogues creates coherent structures in e-mail traffic},
  author  = {Eckmann, Jean-Pierre and Moses, Elisha and Sergi, Danilo},
  journal = {Proc. Natl. Acad. Sci. USA},
  volume  = {101},
  number  = {40},
  pages   = {14333--14337},
  year    = {2004},
  doi     = {10.1073/pnas.0405728101}
}

@article{skantze2021turn,
  author  = {Skantze, Gabriel},
  title   = {Turn-taking in conversational systems and human-robot interaction: A review},
  journal = {Comput. Speech Lang.},
  year    = {2021},
  volume  = {67},
  pages   = {101178},
  doi     = {10.1016/j.csl.2020.101178}
}

@article{kivela2015estimating,
  author  = {Kivel{\"a}, Mikko and Porter, Mason A.},
  title   = {Estimating interevent time distributions from finite observation periods in communication networks},
  journal = {Phys. Rev. E},
  year    = {2015},
  volume  = {92},
  pages   = {052813},
  doi     = {10.1103/PhysRevE.92.052813}
}

@article{limpert2001lognormal,
  author  = {Limpert, Eckhard and Stahel, Werner A. and Abbt, Markus},
  title   = {Log-normal distributions across the sciences: Keys and clues},
  journal = {BioScience},
  year    = {2001},
  volume  = {51},
  number  = {5},
  pages   = {341--352},
  doi     = {10.1641/0006-3568(2001)051[0341:LNDATS]2.0.CO;2}
}

@article{marks2001temporally,
  author  = {Marks, Michelle A. and Mathieu, John E. and Zaccaro, Stephen J.},
  title   = {A temporally based framework and taxonomy of team processes},
  journal = {Acad. Manage. Rev.},
  year    = {2001},
  volume  = {26},
  number  = {3},
  pages   = {356--376},
  doi     = {10.2307/259182}
}

@article{nematzadeh2019information,
  author  = {Nematzadeh, Azadeh and Ciampaglia, Giovanni Luca and Ahn, Yong-Yeol and Flammini, Alessandro},
  title   = {Information overload in group communication: From conversation to cacophony in the {Twitch} chat},
  journal = {R. Soc. Open Sci.},
  year    = {2019},
  volume  = {6},
  number  = {10},
  pages   = {191412},
  doi     = {10.1098/rsos.191412}
}

@article{karsai2012universal,
  author  = {Karsai, M{\'a}rton and Kaski, Kimmo and Barab{\'a}si, Albert-L{\'a}szl{\'o} and Kert{\'e}sz, J{\'a}nos},
  title   = {Universal features of correlated bursty behaviour},
  journal = {Sci. Rep.},
  year    = {2012},
  volume  = {2},
  pages   = {397},
  doi     = {10.1038/srep00397}
}

@article{entin1999adaptive,
  author  = {Entin, Elliot E. and Serfaty, Daniel},
  title   = {Adaptive team coordination},
  journal = {Hum. Factors},
  year    = {1999},
  volume  = {41},
  number  = {2},
  pages   = {312--325},
  doi     = {10.1518/001872099779591196}
}

@article{okada2020long,
  author  = {Okada, Makoto and Yamanishi, Kenji and Masuda, Naoki},
  title   = {Long-tailed distributions of inter-event times as mixtures of exponential distributions},
  journal = {R. Soc. Open Sci.},
  year    = {2020},
  volume  = {7},
  number  = {2},
  pages   = {191643},
  doi     = {10.1098/rsos.191643}
}

@inproceedings{kim2017makes,
  author    = {Kim, Young Ji and Engel, David and Woolley, Anita Williams and Lin, Jeffrey Yu-Ting and McArthur, Naomi and Malone, Thomas W.},
  title     = {What makes a strong team? {Using} collective intelligence to predict team performance in {League of Legends}},
  booktitle = {Proceedings of the 2017 ACM Conference on Computer Supported Cooperative Work and Social Computing (CSCW '17)},
  year      = {2017},
  pages     = {2316--2329},
  publisher = {ACM},
  address   = {New York},
  doi       = {10.1145/2998181.2998185}
}

@article{iacopini2024temporal,
  author  = {Iacopini, Iacopo and Karsai, M{\'a}rton and Barrat, Alain},
  title   = {The temporal dynamics of group interactions in higher-order social networks},
  journal = {Nat. Commun.},
  year    = {2024},
  volume  = {15},
  pages   = {7391},
  doi     = {10.1038/s41467-024-50918-5}
}

@article{woolley2010evidence,
  author  = {Woolley, Anita Williams and Chabris, Christopher F. and Pentland, Alex and Hashmi, Nada and Malone, Thomas W.},
  title   = {Evidence for a collective intelligence factor in the performance of human groups},
  journal = {Science},
  year    = {2010},
  volume  = {330},
  number  = {6004},
  pages   = {686--688},
  doi     = {10.1126/science.1193147}
}

@article{cencetti2021temporal,
  author  = {Cencetti, Giulia and Battiston, Federico and Lepri, Bruno and Karsai, M{\'a}rton},
  title   = {Temporal properties of higher-order interactions in social networks},
  journal = {Sci. Rep.},
  year    = {2021},
  volume  = {11},
  pages   = {7028},
  doi     = {10.1038/s41598-021-86469-8}
}

@article{akaike1974new,
  title   = {A new look at the statistical model identification},
  author  = {Akaike, Hirotugu},
  journal = {IEEE Trans. Autom. Control},
  volume  = {19},
  number  = {6},
  pages   = {716--723},
  year    = {1974},
  doi     = {10.1109/TAC.1974.1100705}
}

@article{garas2012emotional,
  author  = {Garas, Antonios and Garcia, David and Skowron, Marcin and Schweitzer, Frank},
  title   = {Emotional persistence in online chatting communities},
  journal = {Sci. Rep.},
  year    = {2012},
  volume  = {2},
  pages   = {402},
  doi     = {10.1038/srep00402}
}

@article{battiston2020networks,
  author  = {Battiston, Federico and Cencetti, Giulia and Iacopini, Iacopo and Latora, Vito and Lucas, Maxime and Patania, Alice and Young, Jean-Gabriel and Petri, Giovanni},
  title   = {Networks beyond pairwise interactions: Structure and dynamics},
  journal = {Phys. Rep.},
  year    = {2020},
  volume  = {874},
  pages   = {1--92},
  doi     = {10.1016/j.physrep.2020.05.004}
}

@article{schwarz1978estimating,
  title   = {Estimating the dimension of a model},
  author  = {Schwarz, Gideon},
  journal = {Ann. Stat.},
  volume  = {6},
  number  = {2},
  pages   = {461--464},
  year    = {1978},
  doi     = {10.1214/aos/1176344136}
}

@article{karimi,
title = {Structural differences between open and direct communication in an online community},
journal = {Physica A},
volume = {414},
pages = {263-273},
year = {2014},
doi = {10.1016/j.physa.2014.07.037},
author = {Fariba Karimi and Verónica C. Ramenzoni and Petter Holme},
}

@article{holme2019rare,
  title   = {Rare and everywhere: Perspectives on scale-free networks},
  author  = {P Holme},
  journal = {Nat. Commun.},
  volume  = 10,
  pages   = 1016,
  year    = 2019,
  doi     = {10.1038/s41467-019-09038-8}
}

@article{newman2005power,
  title   = {Power laws, {P}areto distributions and {Z}ipf's law},
  author  = {Newman, M. E. J.},
  journal = {Contemp. Phys.},
  volume  = {46},
  number  = {5},
  pages   = {323--351},
  year    = {2005},
  doi     = {10.1080/00107510500052444}
}

@book{karsai_book,
  title     = {Bursty Human Dynamics},
  author    = {M Karsai and H-H Jo and K Kaski},
  publisher = {Springer},
  address={Cham},
  year      = {2017}
}

@book{cox1962renewal,
  title     = {Renewal Theory},
  author    = {Cox, D. R.},
  publisher = {Methuen},
  address = {London},
  year      = {1962}
}

@book{daley2003introduction,
  title     = {An Introduction to the Theory of Point Processes},
  author    = {Daley, D. J. and Vere-Jones, D.},
  publisher = {Springer},
  address={Berlin},
  year      = {2003}
}

\end{document}